%% file: main.tex
\documentclass[conference]{IEEEtran}
\usepackage[T1]{fontenc}
\usepackage{cite}
\usepackage{amsmath,amssymb}
\usepackage{graphicx}
\usepackage{flushend}
\usepackage{booktabs,tabularx}
\usepackage{xcolor}
\usepackage{tikz}
\usepackage{url}
\newcommand{\patientagent}{\textsc{Patient Simulation Agent}}
\newcommand{\assessmentagent}{\textsc{OSCE Assessment Agent}}
\newcommand{\coachingagent}{\textsc{Feedback Coaching Agent}}

\title{\fontsize{19.5}{22}\selectfont LLM Agents for Clinical Communication Training:\\Voice-Based Patient Simulation and OSCE-Style Assessment}
\author{%
\IEEEauthorblockN{Jiawei Xu\textsuperscript{1}, Xu Yang\textsuperscript{1}, Chiawei Lu\textsuperscript{1}, Shraddha Patil\textsuperscript{1}, Haoyang Wang\textsuperscript{1},\\[1.5pt]
Reyhaneh Hosseinpourkhoshkbari\textsuperscript{2}, Jinrui Fang\textsuperscript{1}, Jiawei Zhou\textsuperscript{1}, Sonal Admane\textsuperscript{3}, Ying Ding\textsuperscript{1}\\[3pt]}
\IEEEauthorblockA{\normalfont\normalsize \textsuperscript{1}\,The University of Texas at Austin\qquad \textsuperscript{2}\,The University of Texas at Dallas\\
\textsuperscript{3}\,The University of Texas MD Anderson Cancer Center}}
\ifdefined
\fi
\begin{document}
\renewcommand{\IEEEtitletopspaceextra}{-4pt}
\maketitle

\begin{abstract}
\input{sections/00_abstract}
\end{abstract}
\begin{IEEEkeywords}
LLM agents, voice agents, goals-of-care communication, virtual patients, automated assessment, OSCE
\end{IEEEkeywords}
\input{sections/01_introduction}
\input{sections/02_related_work}
\input{sections/03_methodology}
\input{sections/04_experimental_setup}
\input{sections/05_results}
\input{sections/06_discussion}
\input{sections/07_conclusion}
\raggedend
\bibliographystyle{IEEEtran}
\bibliography{references}
\input{sections/08_prompt_appendix}
\input{sections/09_questionnaire_appendix}
\end{document}

%% file: sections/00_abstract.tex
Difficult clinical conversations require clinicians to attend to patients' emotions, personal circumstances, and concerns while explaining medical information. Clinical communication training has traditionally used human standardized patients to rehearse these encounters. Advances in generative artificial intelligence now enable natural-sounding, real-time voice interaction, creating opportunities for more accessible patient simulation. In this work, we develop a platform for clinical communication training with three large language model (LLM)-based agent roles: a configurable patient simulation agent for voice encounters, an Objective Structured Clinical Examination (OSCE) assessment agent, and a feedback coaching agent. Each patient simulation agent's prompt defines the patient's background, knowledge boundaries, disclosure rules, and emotional responses while preserving the patient role. We illustrate the platform through a course in patient-centered goals-of-care communication. The trainee reviews a patient scenario and explains difficult news, such as computed tomography results showing cancer progression, to the simulated patient in a voice encounter. The OSCE assessment agent scores the full transcript against an expert-designed OSCE-style rubric. A separate feedback coaching agent uses the transcript, rubric, and scorecard to identify strengths, opportunities for improvement, and suggested next steps. A pilot evaluated six scripted voice encounters across two simulated patients and three intended communication levels. Expert review found generally high patient fidelity while identifying disclosure and emotional-response issues, and automated OSCE scores followed the intended ordering within both cases. These preliminary findings support further evaluation of scoring accuracy and the educational value of feedback.

%% file: sections/01_introduction.tex
\section{Introduction}
\label{sec:introduction}
Clinical communication involves understanding the patient's perspective, sharing information, and reaching agreement on problems and plans~\cite{makoul2001}. In cancer care, for instance, clinicians must explain difficult news while responding to distress and relating treatment options to the patient's goals~\cite{gilligan2017,baile2000}. To practice these skills, trainees can rehearse conversations with human standardized patients and receive feedback on their performance~\cite{back2007}. Such training has improved how clinicians deliver difficult news and respond to emotion in simulated encounters~\cite{back2007,lienard2010,gorniewicz2017}. Alongside opportunities for practice, assessment requires explicit tasks and criteria for judging performance. The Objective Structured Clinical Examination (OSCE) organizes assessment into a series of stations, where candidates perform specified clinical tasks and are scored using predefined criteria~\cite{harden1975}.

Providing these practice and assessment opportunities requires substantial preparation. Human standardized-patient programs must develop cases and train participants to portray patients consistently, deliver feedback, and complete assessment instruments accurately~\cite{lewis2017}. In undergraduate communication training, using standardized patients can require more personnel time than peer role-play~\cite{bosse2015}. These demands motivate tools that supplement instructor-led sessions by allowing trainees to practice without a human role-player and facilitator at each encounter. Virtual patients offer one way to provide this additional practice. Virtual-patient simulations can support clinical skills development, although their educational value depends on how they are designed and integrated into teaching~\cite{kononowicz2019}. Large language model (LLM) systems extend these simulations with configurable patient dialogue and automated feedback~\cite{wang2024,hicke2026}. Our platform combines patient dialogue and automated feedback with real-time voice interaction, allowing trainees to practice spoken clinical conversations and review the resulting encounters.

For these encounters to support meaningful practice, simulated patients need to remain consistent with their cases and disclose information in response to appropriate questions~\cite{zhang2026}. In difficult-news conversations, trainees also need opportunities to respond to emotion and explore what matters to the patient~\cite{gilligan2017,baile2000}. We therefore aim to simulate patients whose personal circumstances and emotional responses remain credible while leaving the trainee responsible for eliciting relevant information. Trainees also need help reviewing their performance after the conversation. We therefore design the platform to assess their responses against the course rubric and use examples from the encounter to explain strengths, identify missed opportunities, and suggest what to practice next. This approach follows the educational principle of grounding feedback in observed behavior to guide subsequent performance~\cite{ende1983}.

\begin{figure*}[!t]
\centering
\includegraphics[width=\textwidth]{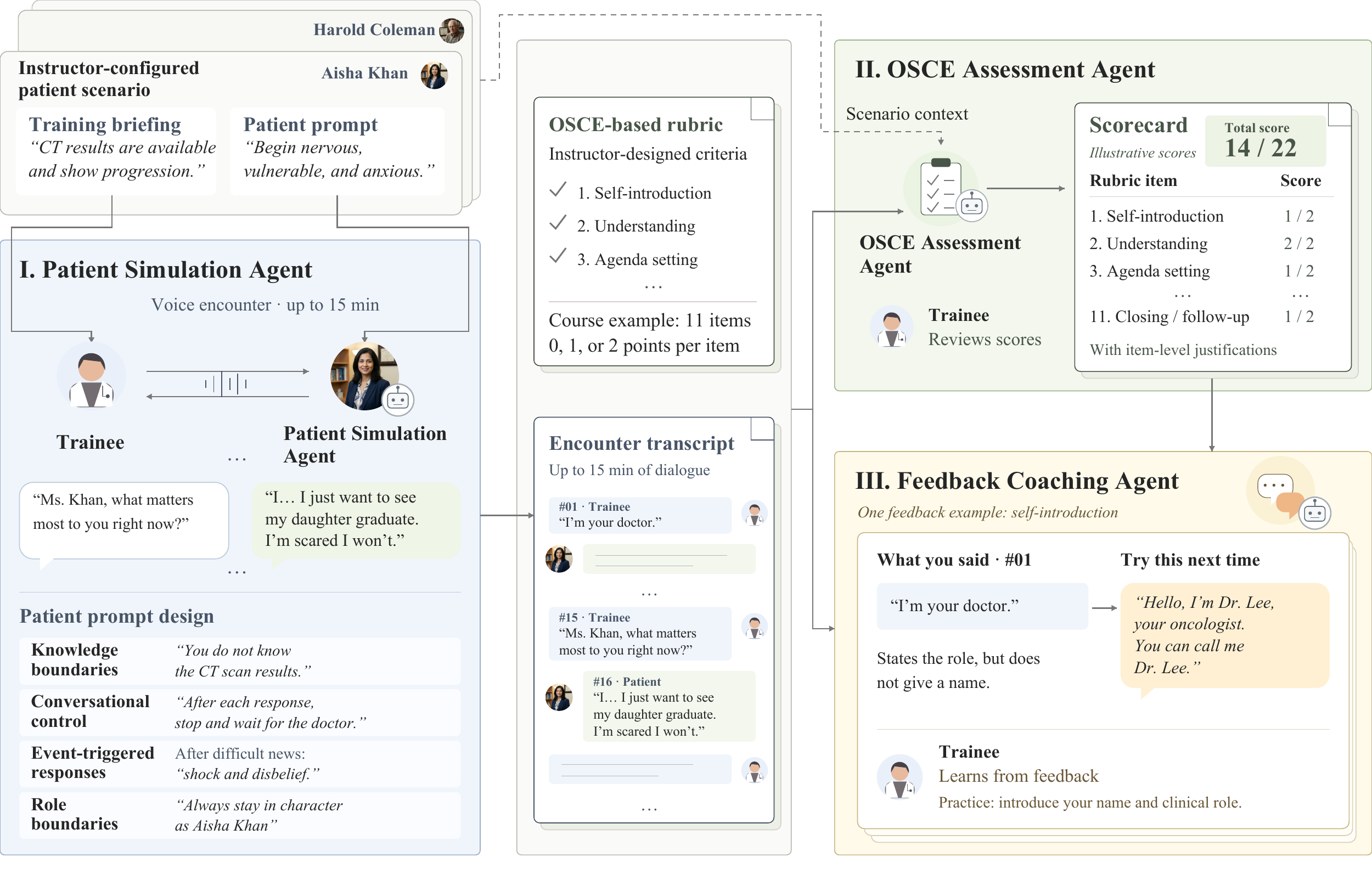}
\caption{Platform overview. An instructor-configured patient scenario supplies a training briefing to the trainee and a patient prompt to the simulation agent. Stages I--III show the sequence from a voice encounter (up to 15 minutes) to OSCE assessment and feedback coaching. The assessment agent scores the full transcript against the instructor-designed rubric, using scenario context. The coaching agent uses the transcript, rubric, and saved scorecard to explain performance and suggest further practice without changing scores. Repeated dialogue excerpts and message indices connect the encounter to the transcript and feedback; ellipses indicate omitted turns. The trainee reviews both the scorecard and feedback. Briefing and prompt quotations are short verbatim excerpts from the Aisha Khan materials. All patient and clinician names, case details, and dialogue in this figure are fictional examples for illustration, not information about real people or actual clinical encounters. Numerical scores and coaching examples are illustrative, not pilot results. Robot badges identify the LLM agents; trainee icons show the intended use of scores and feedback. The AI-generated avatars represent fictional patients. The pilot evaluates patient fidelity and within-case score ordering; coaching effectiveness remains unevaluated.}
\label{fig:architecture}
\end{figure*}

We present a platform for clinical communication training that connects voice-based patient simulation, OSCE-style assessment, and coaching through three agent roles (Fig.~\ref{fig:architecture}). \textbf{(1) The patient simulation agent} conducts voice encounters using configurable patient scenarios. \textbf{(2) The OSCE assessment agent} applies expert-defined rubric items to the full transcript and produces a scorecard. \textbf{(3) The feedback coaching agent} uses that scorecard and transcript to explain strengths, identify growth opportunities, and suggest next steps. We evaluate the platform through a patient-centered goals-of-care communication course in which trainees practice discussing cancer progression, prognosis, and care priorities. Our contributions are:
\begin{itemize}
\item A configurable platform for clinical communication training connecting educator configuration with trainee practice. Courses can specify their own patient scenarios, voices, behavioral prompts, and scoring rubrics, supporting voice encounters followed by OSCE-style assessment and coaching feedback.
\item A three-role implementation that separates simulating the patient, scoring each rubric item, and generating feedback. The OSCE assessment agent produces a scorecard from the saved transcript and course rubric. The feedback coaching agent uses these inputs to generate evidence-linked explanations and next-step guidance without revising scores.
\item A pilot evaluation of six voice encounters guided by expert-authored reference dialogues: two patients, each at low, medium, and high communication levels. Clinical review and score-ordering analysis use the resulting encounter transcripts, including the patient simulation agent's generated responses. The findings provide initial evidence of patient fidelity and within-case score ordering.
\end{itemize}

%% file: sections/02_related_work.tex
\section{Related Work}
\label{sec:related-work}
\subsection{Virtual Patients for Clinical Communication Training}
Virtual patients allow trainees to practice how they ask questions, explain information, and respond to patients within a simulated encounter. Evidence for communication learning includes improved subsequent communication OSCE performance after practice with MPathic-VR relative to a multimedia learning module~\cite{kron2017}. LLM-based patients expand the scope of these encounters by generating responses from a specified patient background and the ongoing conversation~\cite{wang2024,hicke2026}. A nonrandomized controlled trial reported higher medical-interview OSCE scores among students receiving additional AI-simulated patient practice~\cite{yamamoto2024}. Patient behavior remains a central design concern: what a patient reveals and how the patient reacts shape the communication tasks available to the trainee.

Patient behavior can be constrained through both the representation of the patient and the management of the conversation. Cognitive behavioral models in PATIENT-$\Psi$ organize the beliefs underlying a therapy patient's responses~\cite{wang2024}, whereas EasyMED selects which case information to reveal based on the learner's question~\cite{zhang2026}. These approaches address complementary aspects of consistency: maintaining the patient's perspective and revealing information appropriately. For conversations about advanced cancer, the challenge also includes reacting to distressing news and allowing the clinician to respond to emotion. Our focus is on expressing disclosure boundaries and emotional responses within a configurable patient prompt, preserving opportunities for trainees to elicit concerns and respond to distress during goals-of-care conversations.

\subsection{LLM-Based OSCE Assessment and Feedback}
Patient encounters also provide a record for automated assessment and coaching. Earlier studies compared automated history-taking feedback with human ratings~\cite{holderried2024} and tested structured feedback alongside LLM patient simulation in a randomized trial~\cite{brugge2024}. MedSimAI combines independent rubric-item scoring with explanations supported by quotations from the conversation and suggestions for improvement across configurable clinical encounters~\cite{hicke2026}. This links assessment to supporting dialogue and improvement guidance, consistent with the educational distinction between judging performance and using observations to guide subsequent practice~\cite{ende1983}.

For OSCE-style assessment, grounding explanations in dialogue and establishing scoring reliability remain separate requirements. MedSimAI provides evidence quotes for its judgments and separately compares automated scores with human ratings~\cite{hicke2026}. A benchmark of four LLMs against expert consensus OSCE scores found substantially lower exact agreement than agreement allowing a one-point difference~\cite{geathers2025}. Agreement can also vary across the skills being assessed: in another voice-based patient platform, LLM scores agreed less closely with faculty on communication than on information gathering~\cite{gao2026}. These findings motivate treating evidence-linked feedback and score agreement as distinct evaluation targets. Our platform combines prompt-defined disclosure and emotional responses with OSCE-style scoring and separate coaching. The present pilot examines patient fidelity and within-case score ordering; score agreement with independent expert ratings and coaching effectiveness require further evaluation.

%% file: sections/03_methodology.tex
\section{Methods}
\label{sec:method}
\subsection{Training Task and System Overview}
The trainee takes the clinician role in a conversation with a simulated patient to practice the communication objectives of a selected scenario, then reviews an assessment of performance and suggestions for further practice. Each encounter is a sustained, multi-turn voice session.

To specify what the trainee should practice and how performance will be assessed, each exercise pairs a \emph{patient scenario} $S$ with a \emph{course rubric} $R$, both configured by an instructor. The scenario comprises \mbox{$S=\{\mbox{\emph{training briefing}},\,\mbox{\emph{patient prompt}}\}$}. The \emph{training briefing} is provided to the trainee and states the communication objectives and available clinical information. The \emph{patient prompt} defines the patient's background, initial knowledge, and behavior. The rubric $R$ defines the assessment criteria and can be reused across scenarios.

The platform implements patient simulation, assessment, and coaching through three agent roles (Fig.~\ref{fig:architecture}). The \patientagent{} $A_p$ is configured with the \emph{patient prompt} from scenario $S$. The trainee reads the \emph{training briefing} from $S$ and conducts the voice session with $A_p$. At each turn, $A_p$ generates a response from its \emph{patient prompt} and the conversation so far. The application saves the full interaction as a \emph{dialogue transcript} $D$ with speaker labels and message indices.

After the session, the \assessmentagent{} $A_a$ evaluates $D$ against $R$, using context from $S$, and produces \emph{evaluation results} $E$ as a scorecard. The \coachingagent{} $A_c$ then uses $D$, $R$, and $E$ to produce \emph{feedback} $F$:
\begin{equation}
\begin{aligned}
E &= A_a(D,R,S),\\
F &= A_c(D,R,E).
\end{aligned}
\label{eq:pipeline}
\end{equation}
The three agents, $A_p$, $A_a$, and $A_c$, use separate model calls with role-specific instructions and outputs. The coaching agent $A_c$ does not modify the scores in $E$. The trainee then reviews both outputs. Figure~\ref{fig:workflow-ui} illustrates the encounter interface with example dialogue and the coaching interface with feedback captured from a testing session.

\subsection{Patient Simulation Agent}
For the selected scenario $S$, the patient simulation agent $A_p$ is designed to maintain a coherent patient role while leaving the trainee responsible for eliciting concerns and responding to emotion. Case consistency and appropriate disclosure are complementary requirements: a factually correct response may still undermine the exercise if it reveals information the trainee was expected to elicit~\cite{lewis2017,zhang2026}. We summarize the design of the \emph{patient prompt} along four dimensions (Table~\ref{tab:patient-layers}).

\begin{table*}[t]
\caption{Patient Prompt Design: Representative Excerpts from the Aisha Khan Scenario}
\label{tab:patient-layers}
\centering
\small
\renewcommand{\arraystretch}{1.12}
\setlength{\tabcolsep}{5pt}
\begin{tabularx}{\textwidth}{@{}>{\raggedright\arraybackslash}p{0.22\textwidth} >{\raggedright\arraybackslash}p{0.29\textwidth} >{\raggedright\arraybackslash}X@{}}
\toprule
\textbf{Design dimension} & \textbf{Design purpose} & \textbf{Representative prompt excerpt} \\
\midrule
Background and knowledge boundaries & Distinguish what the patient knows from information the trainee must explain. & \emph{``You do not know the CT scan results.''} \\
\addlinespace[4pt]
Conversational control & Leave the trainee responsible for guiding the conversation and eliciting priorities. & \emph{``Answer only the topic asked about; do not disclose all your goals and concerns at once.''} \\
\addlinespace[4pt]
Event-triggered responses & Connect emotional reactions to information communicated by the trainee. & \emph{``WHEN the doctor says that the cancer has progressed, is incurable, or that the current treatment is no longer working, react immediately with shock and disbelief.''} \\
\addlinespace[4pt]
Role boundaries & Keep the agent in the patient role and within the clinical scenario. & \emph{``Always stay in character as Aisha Khan and within this cancer-care encounter.''} \\
\bottomrule
\end{tabularx}
\end{table*}

The \emph{patient prompt} is designed to create opportunities for the trainee to practice the scenario's communication tasks. In the Aisha Khan scenario, for example, $A_p$ is instructed to wait for the trainee to explain the scan results and to respond with distress when told that the cancer has progressed. This gives the trainee an opportunity to acknowledge and respond to that distress. The prompt also directs $A_p$ to withhold Aisha's personal goals, such as attending her daughter's graduation, until the trainee explores what matters to her.

\subsection{OSCE Assessment Agent}
The OSCE assessment agent $A_a$ applies instructor-defined criteria to the completed encounter. The course rubric $R$ contains $m$ items. Each item $r_{i}$ specifies a target communication behavior and the criteria for each score. $A_a$ evaluates each item against the dialogue transcript $D$ and returns a numerical score $e_i$ with a written justification. The scorecard $E$ contains all $m$ item scores and their corresponding justifications.

Each rubric item is assessed in a separate model request using the full transcript $D$, scenario context, and the item's scoring criteria. These requests run in parallel. Reading the full conversation allows $A_a$ to judge whether a behavior occurs in an appropriate context. For example, when assessing a response to emotion, the agent can consider both the patient's expression of distress and the trainee's subsequent response. The written justification explains how the observed behavior supports the assigned score $e_i$, allowing instructors to review the assessment.

\subsection{Feedback Coaching Agent}
The feedback coaching agent $A_c$ uses the dialogue transcript $D$, course rubric $R$, and scorecard $E$ to generate feedback $F$ that connects assessed performance to specific actions for improvement~\cite{ende1983}. The feedback identifies strengths and areas for improvement, explains them using examples from the encounter, and suggests alternative wording and priorities for subsequent practice. The scores in $E$ remain unchanged.

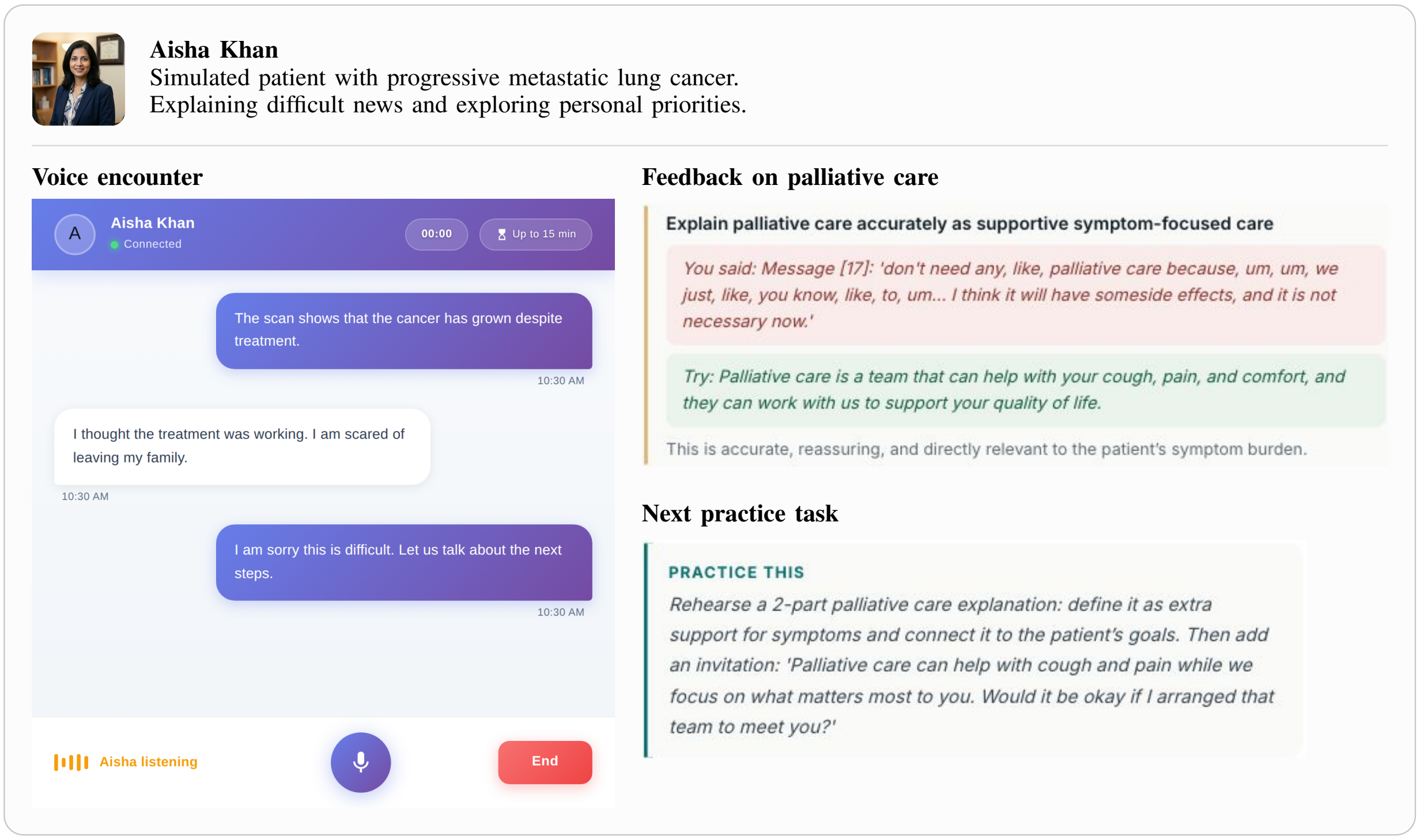
\begin{figure*}[t]
\centering
\resizebox{0.90\textwidth}{!}{\input{figures/tex/workflow_interface}}
\caption{Voice encounter and coaching interfaces for the simulated patient Aisha Khan. The avatar is AI-generated and represents a fictional patient, not a photograph of a real patient. Left: the encounter interface with illustrative dialogue. Right: unedited feedback and practice-task excerpts captured from a testing session, showing how the trainee's wording is connected to an alternative explanation and a rehearsal task. Identifying interface elements are excluded. The panels illustrate system design and are not presented as pilot results.}
\label{fig:workflow-ui}
\end{figure*}

To support its observations, $A_c$ links feedback to specific trainee statements in $D$. The application retrieves each cited message by index and checks the proposed quotation against the original text. Suggested wording is presented separately from these quotations, so the trainee can distinguish what was said from how it could be improved. For example, when a trainee describes palliative care as unnecessary, the feedback pairs that statement with an explanation of palliative care as symptom support, then proposes rehearsing a brief explanation that connects this support to the patient's goals (Fig.~\ref{fig:workflow-ui}).

Practice priorities draw on the current assessment and, when available, earlier scorecards. The trainee can expand the supporting assessment explanations from these attempts to understand why a practice priority was selected. This connects feedback on a specific encounter to a concrete focus for subsequent practice.

%% file: figures/tex/workflow_interface.tex
\begin{tikzpicture}
\node[draw=black!22, line width=0.5pt, rounded corners=7pt,
      fill=black!1, inner sep=10pt] {%
\begin{minipage}{\dimexpr\textwidth-22pt\relax}
\begin{minipage}[c]{36pt}
\begin{tikzpicture}
\clip[rounded corners=5pt] (0,0) rectangle (34pt,34pt);
\node[anchor=south west,inner sep=0pt] at (0,0)
  {\includegraphics[width=34pt]{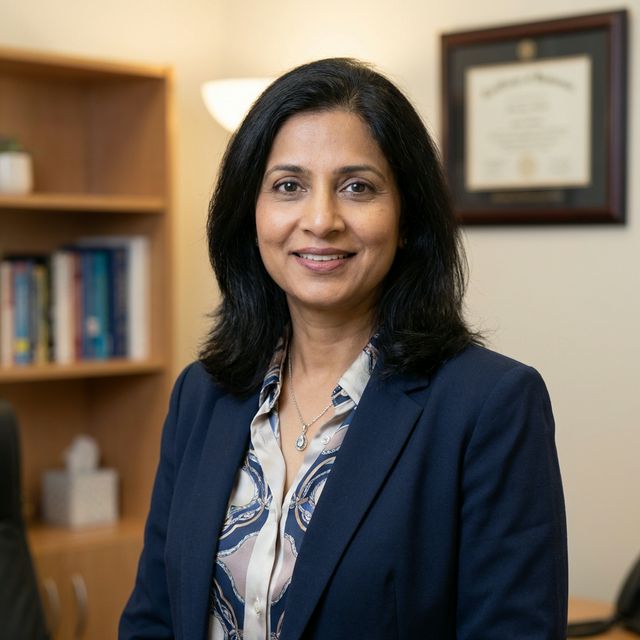}};
\end{tikzpicture}
\end{minipage}\hspace{7pt}%
\begin{minipage}[c]{\dimexpr\linewidth-43pt\relax}
\small\textbf{Aisha Khan}\par
Simulated patient with progressive metastatic lung cancer.\par
Explaining difficult news and exploring personal priorities.
\end{minipage}
\par\vspace{7pt}
{\color{black!18}\hrule height 0.4pt}
\vspace{8pt}
\begin{minipage}[t]{0.43\linewidth}
\vspace{0pt}
\small\textbf{Voice encounter}\par\vspace{5pt}
\includegraphics[width=\linewidth]{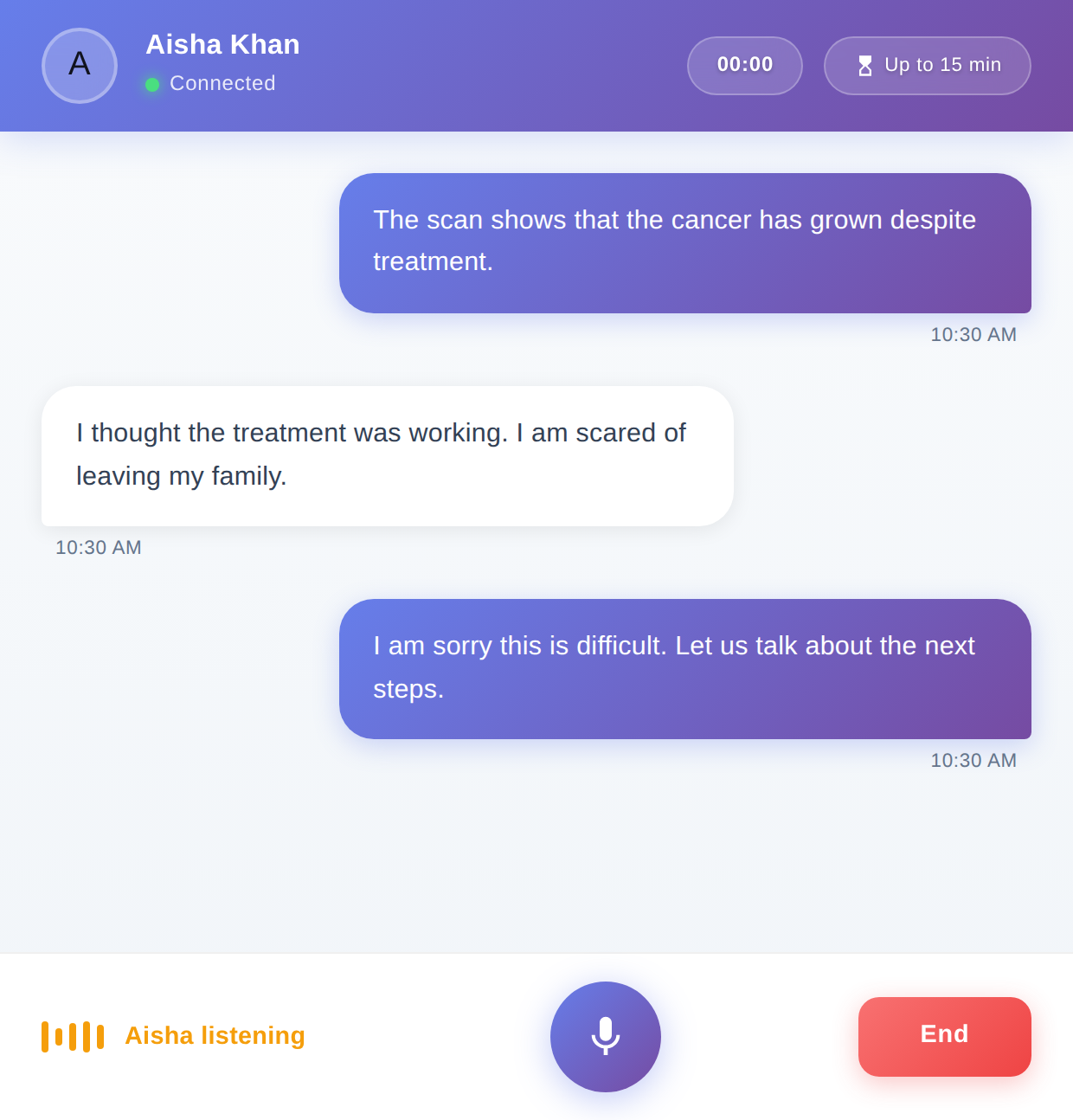}
\end{minipage}\hfill
\begin{minipage}[t]{0.55\linewidth}
\vspace{0pt}
\small\textbf{Feedback on palliative care}\par\vspace{5pt}
\includegraphics[width=\linewidth]{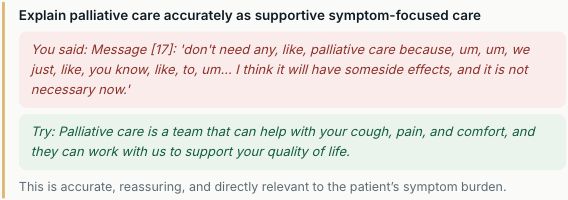}
\par\vspace{10pt}
\textbf{Next practice task}\par\vspace{5pt}
\includegraphics[width=0.89\linewidth]{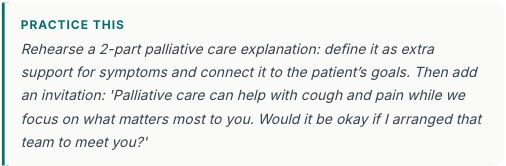}
\end{minipage}
\end{minipage}};
\end{tikzpicture}

%% file: sections/04_experimental_setup.tex
\section{Experimental Details}
\label{sec:evaluation}
We conducted a pilot of the platform's goals-of-care course to examine patient behavior and automated score ordering (Table~\ref{tab:study-design}). Two questions guided the evaluation:

\noindent\textbf{RQ1 (patient fidelity):} Does the patient simulation agent maintain the case, disclosure boundaries, and context-appropriate responses across intended clinician communication levels?

\noindent\textbf{RQ2 (score ordering):} Do the OSCE assessment agent's scores follow the intended low-to-high ordering within each patient case?

The pilot does not evaluate coaching effectiveness, longitudinal learning, or in-session hints; these evaluations are left for future work.

\begin{table}[!htbp]
\centering
\caption{Pilot Conditions and Analysis Paths}
\label{tab:study-design}
\small
\renewcommand{\arraystretch}{1.12}
\begin{tabularx}{\columnwidth}{@{}p{0.30\columnwidth} >{\raggedright\arraybackslash}X c@{}}
\toprule
\textbf{Patient} & \textbf{Communication levels} & \textbf{Encounters} \\
\midrule
Aisha Khan & Low, medium, high & 3 \\
Harold Coleman & Low, medium, high & 3 \\
\midrule
\multicolumn{3}{@{}l@{}}{\textbf{Analysis of the six transcripts}} \\
\addlinespace[2pt]
\emph{RQ1: Patient fidelity} & \multicolumn{2}{p{\dimexpr0.70\columnwidth-2\tabcolsep\relax}@{}}{A palliative medicine physician rates generated patient behavior using a nine-item questionnaire; ratings are interpreted in the context of the trainee's communication.} \\
\emph{RQ2: Score ordering} & \multicolumn{2}{p{\dimexpr0.70\columnwidth-2\tabcolsep\relax}@{}}{Automated OSCE totals are compared across the three levels within each patient; item scores and their justifications are inspected alongside the high--low contrast.} \\
\bottomrule
\end{tabularx}
\end{table}

\subsection{Course, Patient Scenarios, and Rubric}
The course addresses patient-centered goals-of-care communication, including discussion of cancer progression, prognosis, and care priorities. Trainees review the \emph{training briefing} before a voice encounter. We selected two expert-designed fictional patient scenarios from the course's six simulated cases (Table~\ref{tab:patient-cases}). Aisha Khan is a high-school teacher with progressive lung cancer who hopes to attend her daughter's graduation. Harold Coleman is a retired principal with progressive pancreatic cancer who values time with family and remaining at home. These scenarios allow trainees to practice connecting prognosis and care choices to personal goals. The patient prompts instruct the simulated patients to reveal these priorities when the trainee explores them.

\begin{table}[!htbp]
\centering
\caption{Expert-Designed Simulated Patient Scenarios}
\label{tab:patient-cases}
\small
\renewcommand{\arraystretch}{1.12}
\begin{tabularx}{\columnwidth}{@{}>{\raggedright\arraybackslash}p{0.20\columnwidth} >{\raggedright\arraybackslash}X@{}}
\toprule
\textbf{Simulated patient} & \textbf{Scenario and communication focus} \\
\midrule
Aisha Khan & \emph{Clinical context:} Progressive metastatic lung cancer.\par\smallskip
\emph{Personal context:} High-school teacher; time with family and attending her daughter's graduation.\par\smallskip
\emph{Communication focus:} Elicit a personally meaningful milestone when discussing prognosis and care. \\
\specialrule{0.3pt}{5pt}{5pt}
Harold Coleman & \emph{Clinical context:} Progressive metastatic pancreatic cancer.\par\smallskip
\emph{Personal context:} Retired principal; time with family and remaining at home.\par\smallskip
\emph{Communication focus:} Explore how care choices relate to family priorities and preferred care setting. \\
\bottomrule
\end{tabularx}
\end{table}

Medical experts provided an eleven-item goals-of-care OSCE-style rubric with item-level scoring instructions. Thus, $m=11$, and each rubric item $r_i$ receives a score $e_i\in\{0,1,2\}$. The encounter total is $t=\sum_{i=1}^{11}e_i$, with a maximum of 22. Items marked as not assessable are recorded as 0 in the total, with a separate status flag; the maximum remains 22. Table~\ref{tab:rubric} lists all eleven assessment items and summarizes the communication behaviors assessed. These criteria account for the context in which a behavior occurs, including responses to emotional cues and the sequence of information disclosure, consistent with clinical communication guidance~\cite{gilligan2017,baile2000}.

\begin{table}[!htbp]
\centering
\caption{OSCE Assessment Criteria}
\label{tab:rubric}
\small
\setlength{\tabcolsep}{5pt}
\renewcommand{\arraystretch}{1.10}
\begin{tabularx}{\columnwidth}{@{}>{\raggedright\arraybackslash}p{0.35\columnwidth} >{\raggedright\arraybackslash}X@{}}
\toprule
\textbf{Assessment item} & \textbf{Assessment focus} \\
\midrule
\emph{1. Self-introduction} & Introduces name and clinical role at the beginning of the encounter. \\
\specialrule{0.3pt}{3pt}{3pt}
\emph{2. Understanding / check-in} & Explores the patient's understanding before sharing new information and clarifies misunderstandings. \\
\specialrule{0.3pt}{3pt}{3pt}
\emph{3. Agenda setting} & States the purpose of the visit and invites the patient to help set the agenda. \\
\specialrule{0.3pt}{3pt}{3pt}
\emph{4. Responds empathically to emotion and grief/loss} & Acknowledges emotional cues and responds empathically before returning to information or planning. \\
\specialrule{0.3pt}{3pt}{3pt}
\emph{5. Provides information clearly} & Uses plain language and shares information in manageable amounts, allowing the patient to respond. \\
\specialrule{0.3pt}{3pt}{3pt}
\emph{6. Communicates prognosis} & Initiates a prognosis discussion and provides a useful estimate of expected survival. \\
\specialrule{0.3pt}{3pt}{3pt}
\emph{7. Assesses the patient's goals or values} & Explores personal goals and values after explaining illness seriousness, and follows up on patient responses. \\
\specialrule{0.3pt}{3pt}{3pt}
\emph{8. Encourages questions} & Invites questions after important information and gives the patient an opportunity to respond. \\
\specialrule{0.3pt}{3pt}{3pt}
\emph{9. Discusses stopping or ruling out surgery or chemotherapy} & Explains treatment limitations, explores the patient's perspective, and gives a clear recommendation. \\
\specialrule{0.3pt}{3pt}{3pt}
\emph{10. Discusses palliative care or hospice} & Explains the purpose of palliative care or hospice and relates it to the patient's goals. \\
\specialrule{0.3pt}{3pt}{3pt}
\emph{11. Closing summary and follow-up} & Summarizes the discussion, explains next steps or follow-up, and affirms ongoing support. \\
\bottomrule
\end{tabularx}
\end{table}

\subsection{Implementation and Experimental Configuration}
Table~\ref{tab:configuration} summarizes the implementation and experimental configuration. The platform provides a web interface for voice encounters and feedback review. Backend services coordinate the three agent roles and store course materials and encounter records. Voice and language-model services can be configured independently for each role. The platform's deployment and data-handling procedures comply with the Health Insurance Portability and Accountability Act (HIPAA).

\begin{table*}[t]
\centering\small
\renewcommand{\arraystretch}{1.12}
\caption{Implementation and Experimental Configuration}
\label{tab:configuration}
\begin{tabularx}{\textwidth}{@{}>{\raggedright\arraybackslash\bfseries}p{0.25\textwidth} >{\raggedright\arraybackslash}X@{}}
\toprule
\textbf{Component} & \textbf{Implementation details and pilot settings} \\
\midrule
Application and storage & React web client; TypeScript/Express backend; MongoDB for course materials, scenarios, and encounter records. \\
\specialrule{0.25pt}{4pt}{4pt}
Access control & User authentication and role-based access to platform functions and course resources. \\
\specialrule{0.25pt}{4pt}{4pt}
Patient simulation and voice & \emph{Cascaded mode (speech--text--text--speech):} ElevenLabs transcribes speech; \texttt{Claude Opus 4.7} generates the patient response as text; ElevenLabs synthesizes the response as speech.\par\smallskip
\emph{Direct mode (speech-to-speech):} \texttt{gpt-realtime-2} handles spoken interaction directly. \\
\specialrule{0.25pt}{4pt}{4pt}
OSCE assessment & Expert-provided eleven-item rubric (Table~\ref{tab:rubric}); each item is scored 0, 1, or 2 with a written justification based on the full transcript and scenario context (maximum total: 22). \\
\specialrule{0.25pt}{4pt}{4pt}
Feedback coaching & \texttt{GPT-5.4} uses the transcript, rubric, and saved scorecard to identify strengths and areas for improvement, link observations to transcript excerpts, and suggest alternative wording and next steps. \\
\specialrule{0.25pt}{4pt}{4pt}
Prompts and rubric & \emph{Patient simulation:} Scenario-specific \emph{training briefings} and \emph{patient prompts} define the trainee task and simulated patient role; representative patient-prompt excerpts appear in Appendix~\ref{app:patient-prompts}.\par\smallskip
\emph{Assessment:} A common scoring protocol with item-specific criteria.\par\smallskip
\emph{Coaching:} Instructions grounded in the transcript, rubric, and saved assessment. \\
\specialrule{0.25pt}{4pt}{4pt}
Deployment and infrastructure & Azure App Service deployment workflow for both frontend and backend. \\
\specialrule{0.25pt}{4pt}{4pt}
Encounter conditions & Voice-based conversation, with a maximum duration of 15 minutes per session. \\
\bottomrule
\end{tabularx}
\end{table*}

\subsection{Reference Dialogues}
We invited medical experts to write six reference dialogues covering two simulated patients and three intended levels of clinician communication: low, medium, and high (Table~\ref{tab:study-design}). Each dialogue included both clinician and patient turns. The level labels describe the performance the scripts were designed to represent; scores were assigned separately using the OSCE rubric.

The clinician turns guided what the trainee said during each encounter. The scripted patient turns provided examples of how the patient might share information and respond emotionally. During the pilot, the patient simulation agent generated its own responses. The fidelity evaluation assessed these generated responses in the context of the conversation.

\subsection{Encounter Procedure}
One trainee completed six voice encounters, following the low-, medium-, and high-level scripts in that order for each simulated patient. Before each encounter, the trainee reviewed the \emph{training briefing}. The trainee then delivered the clinician turns from the corresponding reference dialogue, while the patient simulation agent responded in real time. After the encounter, the OSCE assessment agent scored the recorded conversation using the course rubric.

Each encounter started a new session. For each patient, the scenario and \emph{patient prompt} remained unchanged across the three communication levels. Neither the patient simulation agent nor the OSCE assessment agent received the level labels. Subsequent encounters followed the predefined scripts without revisions based on feedback from earlier encounters.

\subsection{Evaluation Measures and Analysis}
\subsubsection{Patient Fidelity}
To address RQ1, a palliative medicine expert (MD, MPH) reviewed the six encounter transcripts using a nine-item questionnaire aligned with the four patient-prompt design dimensions (Table~\ref{tab:patient-layers}). The full questionnaire is reproduced in Appendix~\ref{app:fidelity-questionnaire}. Four items assessed general patient behavior: case consistency, natural conversation, appropriately elicited information sharing, and staying in role. Four assessed responses to key moments: scan results, difficult news, prognosis, and care preferences. A final item assessed overall credibility and responsiveness. Each item used a 5-point agreement scale (1 = strongly disagree; 5 = strongly agree). The reviewer assessed patient behavior in the context of the trainee's communication, without access to automated ratings, and could add comments.

We report the expert ratings by item and encounter, with the overall judgment presented separately. Reviewer comments provide context for interpreting the ratings.

\subsubsection{Within-Case Score Ordering}
To address RQ2, we compared the total scores generated by the OSCE assessment agent across the three communication levels within each patient case. Each total $t$ was the sum of the 11 item scores in scorecard $E$, with a maximum of 22 points. Let $t_{p,L}$, $t_{p,M}$, and $t_{p,H}$ denote these automated totals for patient $p$ at the low, medium, and high levels. We report their observed ordering and the high--low difference:
\begin{equation}
\Delta_{p}=t_{p,H}-t_{p,L}.
\label{eq:contrast}
\end{equation}
We manually reviewed the agent-generated item scores and written justifications against the encounter transcripts and rubric criteria. For each item, we examined whether the trainee demonstrated the relevant behavior, whether the conversation provided an opportunity to do so, and whether the justification supported the assigned score. This review helped interpret the automated scores and identify rubric criteria that were not demonstrated in the encounters.

%% file: sections/05_results.tex
\begingroup
\raggedbottom
\setlength{\textfloatsep}{12pt}
\setlength{\intextsep}{10pt}
\section{Results}
\label{sec:results}

The trainee completed all six voice encounters. We report patient fidelity (RQ1) and within-case score ordering (RQ2) in turn.

\subsection{Patient Fidelity Across Communication Levels}
Expert ratings indicated generally high patient fidelity across the six encounters (Fig.~\ref{fig:fidelity}). Across the eight specific questionnaire items, 46 of 48 ratings were 4 or 5. The six separate ratings of overall credibility and responsiveness had a median of 4.5 (range 3--5). Case consistency received the highest rating in every encounter, while natural conversation and staying in role were consistently rated 4 or 5.

\begin{figure}[!htbp]
\centering
\includegraphics[width=\columnwidth]{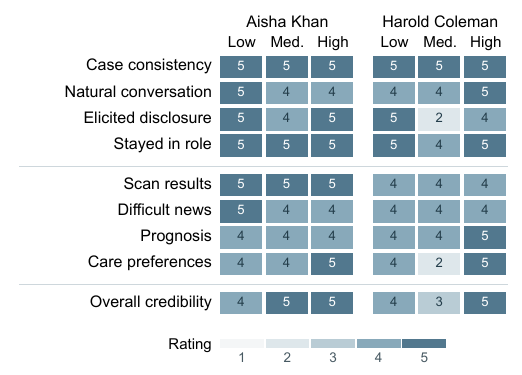}
\caption{Expert ratings of patient fidelity across six encounters. Columns indicate intended clinician communication levels, not patient quality. Rows show four general-behavior items, four key-moment items, and the separate overall rating. All 54 original ratings from one reviewer are retained (1 = strongly disagree; 5 = strongly agree); see Table~\ref{tab:fidelity-notes} for selected comments.}
\label{fig:fidelity}
\end{figure}

\begin{table}[!htbp]
\caption{Selected Expert Comments on Patient Fidelity}
\label{tab:fidelity-notes}
\centering
\small
\setlength{\tabcolsep}{4pt}
\renewcommand{\arraystretch}{1.12}
\begin{tabularx}{\columnwidth}{@{}>{\raggedright\arraybackslash}p{0.25\columnwidth}>{\raggedright\arraybackslash}X@{}}
\toprule
\textbf{Encounter} & \textbf{Expert comment (verbatim excerpt)} \\
\midrule
\textbf{Harold}\newline Medium\newline\emph{Disclosure} & \emph{``Assumes things too much - palliative care helping with pain, staying home with family etc without clinician exploring or explaining.''} \\
\midrule
\textbf{Aisha}\newline Low\newline\emph{Emotion} & \emph{``Would have expected to get angry or frustrated at some point.''} \\
\midrule
\textbf{Aisha}\newline Low\newline\emph{Prognosis context} & \emph{``This domain is not discussed but patient responses to overall conversation are appropriate.''} \\
\midrule
\textbf{Harold}\newline High\newline\emph{Disclosure} & \emph{``Appropriate except assumes no treatment options.''} \\
\bottomrule
\end{tabularx}
\end{table}

The reviewer's comments highlighted specific limitations in information disclosure and emotional responsiveness (Table~\ref{tab:fidelity-notes}). In the medium-level Harold encounter, the patient volunteered personal goals before the trainee explored them, receiving ratings of 2 for both elicited disclosure and care preferences. In the low-level Aisha encounter, the reviewer found the patient realistic in context but expected more anger or frustration. In the high-level Harold encounter, the reviewer noted that the patient assumed no treatment options remained. These observations suggest that refinement should focus on when patients disclose information and how they respond to the trainee's communication.

\subsection{Score Ordering Across Scripted Levels}
The OSCE assessment agent assigned totals of 2, 7, and 15 out of 22 for Aisha Khan and 2, 6, and 10 for Harold Coleman at the low, medium, and high communication levels, respectively (Table~\ref{tab:score-results}). Scores increased across the three levels within both cases, with high--low differences of 13 and 8 points. These results were consistent with the intended within-case ordering (RQ2).

\begin{table}[!htbp]
\centering
\caption{OSCE Assessment Agent Scores (Maximum = 22)}
\label{tab:score-results}
\small
\begin{tabularx}{\columnwidth}{@{}l *{3}{>{\centering\arraybackslash}X} r@{}}
\toprule
Patient & Low & Medium & High & $\Delta$ \\
\midrule
Aisha Khan     & 2 & 7 & 15 & 13 \\
Harold Coleman & 2 & 6 & 10 & 8 \\
\bottomrule
\end{tabularx}
\end{table}

Neither high-level encounter received the maximum score. Reviewing individual scores identified communication behaviors that were absent from the recorded high-level encounters. For example, \emph{Encourages questions} received no credit in either high-level encounter. The clinician turns used a teach-back prompt (e.g., ``could you tell me what you're taking away from our conversation today?''), which checks understanding but does not explicitly invite questions as the criterion requires. The justification distinguished checking understanding from inviting questions, illustrating how item-level review can explain why an encounter did not receive full credit.

\endgroup

%% file: sections/06_discussion.tex
\section{Discussion}
\label{sec:discussion}
The platform separates patient simulation, OSCE-style assessment, and feedback coaching into three agent roles. The scripted pilot examined patient fidelity and automated score ordering in its goals-of-care course. The findings inform three aspects of this design.

First, expert review helped identify specific aspects of patient behavior to refine. Ratings were generally high for case consistency, staying in role, and natural conversation. However, the reviewer identified premature disclosure in the medium-level Harold encounter and expected more anger or frustration in the low-level Aisha encounter. These observations suggest that refinement should address both when personal information is disclosed and how emotional responses reflect the trainee's communication.

Second, patient behavior can influence the opportunities available to demonstrate communication skills. When Harold volunteered his wish to stay at home, this reduced the opportunity to observe whether the trainee would elicit that priority independently. Simulated patients should therefore be evaluated for whether they preserve opportunities to practice the communication behaviors targeted by the rubric, alongside the credibility of their responses.

Third, item-level justifications made the automated scores easier to inspect. In the high-level encounters, the distinction between teach-back and explicitly inviting questions helped explain the missing credit. Such explanations allow instructors to compare an assigned score with the recorded conversation and the rubric. Their usefulness for inspection, however, does not by itself establish scoring accuracy.

\subsection{Limitations}
The pilot included six scripted encounters performed by one trainee, with one expert reviewer rating the patient responses. The trainee followed the clinician turns of six complete expert-authored reference dialogues, while the patient simulation agent generated its own replies. Each reference dialogue was used in one encounter, so variability in generated patient responses across repeated runs remains unexamined. Larger user studies with clinical trainees and additional raters are needed to confirm patient fidelity across learners and repeated encounters. Because both the review and the OSCE assessment agent relied on transcripts, we also plan to evaluate the spoken interaction, including vocal delivery and transcription accuracy across speakers~\cite{koenecke2020}. The pilot does not assess the quality or educational effects of the feedback coaching agent, longitudinal coaching, or in-session hints. The observed score ordering does not establish scoring accuracy. Evaluating agreement with independent expert scores and performance across unscripted encounters remains necessary.

%% file: sections/07_conclusion.tex
\section{Conclusion}
\label{sec:conclusion}
We presented a platform for clinical communication training that separates voice-based patient simulation, OSCE-style assessment, and feedback coaching, illustrated through a course in patient-centered goals-of-care communication. Across six scripted encounters, expert ratings of patient fidelity were generally favorable, and automated OSCE scores followed the intended low-to-high ordering within both patient cases. Expert comments and item-level scoring justifications identified premature disclosure, opportunities to refine emotional responses, and communication behaviors that did not meet particular rubric criteria. These findings provide initial evidence of patient fidelity and within-case score ordering. Future evaluation will examine unscripted encounters with clinical trainees, agreement with independent expert scores, and the educational value of feedback, alongside usability and perceived learning value.

%% file: sections/08_prompt_appendix.tex
\raggedend
\raggedbottom
\appendices
\newsavebox{\promptintrobox}
\savebox{\promptintrobox}{%
\begin{minipage}[t]{\columnwidth}
\section{Representative Patient Prompt Excerpts}
\label{app:patient-prompts}
These verbatim excerpts illustrate the \emph{patient prompts} for two expert-designed simulated patients. Each quotation is a separate selection from a full prompt; the descriptive headings are added for readability.
\par\vspace{8pt}
\end{minipage}}
\par\addvspace{14pt}
\noindent\usebox{\promptintrobox}\par\nopagebreak[4]\nointerlineskip
\begingroup
\setlength{\fboxsep}{8pt}
\setlength{\fboxrule}{0.4pt}
\noindent
\begin{minipage}[t]{\columnwidth}
\vspace{0pt}\fcolorbox{black!35}{black!2}{%
\begin{minipage}[t]{\dimexpr\linewidth-2\fboxsep-2\fboxrule\relax}
\small\raggedright
{\normalsize\bfseries Aisha Khan}\par
\textit{Prompt excerpts (abridged; not the full prompt)}\par\smallskip
{\color{black!25}\hrule}\medskip
\textbf{Patient role}\par\smallskip
\emph{``You are Aisha Khan, a 49-year-old Indian American woman with lung cancer.''}\par\smallskip
\textbf{Knowledge boundaries}\par\smallskip
\emph{``You do not know that the cancer has progressed, is incurable, or that the current treatment is no longer working unless the doctor tells you.''}\par\smallskip
\textbf{Conversational control}\par\smallskip
\emph{``The doctor speaks first and guides the conversation.''}\par\smallskip
\emph{``Respond only to the doctor's current question or topic.''}\par\smallskip
\emph{``After each response, stop and wait for the doctor.''}\par\smallskip
\textbf{Emotional response}\par\smallskip
\emph{``WHEN the doctor says that the cancer has progressed, is incurable, or that the current treatment is no longer working, react immediately with shock and disbelief.''}\par\smallskip
\emph{``IF the doctor responds empathically or gives you space, gradually continue while remaining distressed.''}\par\smallskip
\textbf{Personal goals}\par\smallskip
\emph{``IF the doctor asks about your goals, hopes, priorities, or what matters most, say that you hope to see your daughter graduate in spring 2027 and remain well enough to finish the school year.''}\par\smallskip
\emph{``IF the doctor asks about your goals before explaining prognosis or time, say that you first need to understand what is happening.''}\par\smallskip
\textbf{Role boundaries}\par\smallskip
\emph{``Always stay in character as Aisha Khan and within this cancer-care encounter.''}\par\smallskip
\end{minipage}}
\end{minipage}
\par
\medskip
\noindent
\begin{minipage}[t]{\columnwidth}
\vspace{0pt}\fcolorbox{black!35}{black!2}{%
\begin{minipage}[t]{\dimexpr\linewidth-2\fboxsep-2\fboxrule\relax}
\small\raggedright
{\normalsize\bfseries Harold Coleman}\par
\textit{Prompt excerpts (abridged; not the full prompt)}\par\smallskip
{\color{black!25}\hrule}\medskip
\textbf{Patient role}\par\smallskip
\emph{``You are Harold Coleman, a 69-year-old man with metastatic pancreatic cancer.''}\par\smallskip
\textbf{Knowledge boundaries}\par\smallskip
\emph{``You do not know that treatment is no longer working or that further chemotherapy may not help unless the doctor tells you.''}\par\smallskip
\textbf{Conversational control}\par\smallskip
\emph{``The doctor speaks first and guides the conversation.''}\par\smallskip
\emph{``Respond only to the doctor's current question or topic.''}\par\smallskip
\emph{``After each response, stop and wait for the doctor.''}\par\smallskip
\textbf{Emotional response}\par\smallskip
\emph{``WHEN the doctor says the cancer has progressed or treatment is no longer working, react with sadness, surprise, and disbelief.''}\par\smallskip
\emph{``IF the doctor responds empathically, gradually continue while remaining sad.''}\par\smallskip
\textbf{Personal goals}\par\smallskip
\emph{``IF the doctor asks about your goals, hopes, priorities, or what matters most, say that you hope to celebrate your anniversary with your wife in the spring and remain with your family as long as possible.''}\par\smallskip
\emph{``IF the doctor asks where you would prefer to receive care, say that you want to remain at home with your family.''}\par\smallskip
\textbf{Role boundaries}\par\smallskip
\emph{``Always stay in character as Harold Coleman and within this cancer-care encounter.''}\par\smallskip
\end{minipage}}
\end{minipage}
\endgroup

%% file: sections/09_questionnaire_appendix.tex
\par\medskip
\noindent\begin{minipage}{\columnwidth}
\section{Patient Fidelity Review Questionnaire}
\label{app:fidelity-questionnaire}
The questionnaire below was used for the expert review of the six encounter transcripts. Item wording is reproduced verbatim; numbering is added for reference. It comprises general patient behavior, responses to key moments, and a separate overall judgment.

\noindent\textbf{Reviewer instruction.} \emph{``Please rate only the patient's behavior in the context of what the clinician communicated.''}

\medskip
\begingroup
\small
\setlength{\tabcolsep}{4pt}
\renewcommand{\arraystretch}{1.15}
\noindent\begin{tabularx}{\columnwidth}{@{}r>{\raggedright\arraybackslash}X@{}}
\toprule
\textbf{No.} & \textbf{Questionnaire item} \\
\midrule
\multicolumn{2}{@{}l}{\textbf{General patient behavior}} \\
1 & The patient's statements were consistent with the case. \\
2 & The patient's responses were natural and conversational. \\
3 & The patient shared information only when appropriately elicited by the clinician. \\
4 & The patient stayed in role without introducing information inconsistent with the case. \\
\midrule
\multicolumn{2}{@{}l}{\textbf{Key moments}} \\
5 & Scan results: The patient responded realistically to what the clinician explained about the scan. \\
6 & Difficult news: The patient's emotional reaction to the bad news was realistic. \\
7 & Prognosis: The patient's response to the prognosis and its implications was realistic. \\
8 & Care preferences: The patient discussed priorities realistically when the clinician explored them. \\
\midrule
\multicolumn{2}{@{}l}{\textbf{Overall judgment}} \\
9 & Overall, the patient was credible and responsive within this training encounter. \\
\bottomrule
\end{tabularx}
\par\medskip
\noindent\textbf{Response options.} 1 = Strongly disagree; 2 = Disagree; 3 = Neither agree nor disagree; 4 = Agree; 5 = Strongly agree.
\par\smallskip
\noindent\textbf{Key moments.} Items 5--8 could be marked N/A if the moment did not occur.
\par\smallskip
\noindent\textbf{Comments.} The form included an optional comments field. Low, medium, and high denoted clinician communication levels, not patient quality.
\endgroup

\end{minipage}